\documentclass[%
 aip,
 amsmath,amssymb,
 reprint,%
]{revtex4-2}

\usepackage{graphicx}
\usepackage{dcolumn}
\usepackage{bm}

\usepackage[utf8]{inputenc}
\usepackage[T1]{fontenc}
\usepackage{mathptmx}
\usepackage{etoolbox}
\usepackage{xcolor}
\newcommand{\dd}{\mathrm d}
\newcommand{\DT}{D_{\mathrm T}}
\newcommand{\gT}{\gamma_{\mathrm T}}
\newcommand{\DR}{D_{\mathrm R}}
\newcommand{\gR}{\gamma_{\mathrm R}}
\newcommand{\Da}{D_{\mathrm a}}
\newcommand{\Pe}{\text{P\'e}}
\newcommand{\kb}{k_{\mathrm B}}
\newcommand{\av}[1]{\left\langle #1\right\rangle}
\newcommand{\iu}{\mathrm i}

\begin{document}

\preprint{AIP/123-QED}

\title[Hyperuniformity in the active one-component plasma]{Hyperuniformity in the active one-component plasma}

\author{Christian Bair}
\affiliation{Institut f\"ur Theoretische Physik II: Weiche Materie, Heinrich-Heine-Universit\"at D\"usseldorf, 40225 Germany}

\author{Ren\'e Wittmann}
\affiliation{Institute for Foods of Animal Origin, Max Rubner-Institut, 95326 Kulmbach, Germany}
\affiliation{Institut f\"ur Theoretische Physik II: Weiche Materie, Heinrich-Heine-Universit\"at D\"usseldorf, 40225 Germany}

\author{Michael A. Klatt}
\affiliation{German Aerospace Center (DLR), Institute for AI Safety and Security, 89081 Germany}
\affiliation{German Aerospace Center (DLR), Institute of Frontier Materials on Earth and in Space, Functional, Granular, and Composite Materials, 51170 Germany}
\affiliation{Department of Physics, Ludwig-Maximilians-Universität München, 80799 Germany}

\author{Erdal C. O\u{g}uz}
\email{ecoguz@iphy.ac.cn}
\affiliation{Key Laboratory of Soft Matter Physics, Institute of Physics, Chinese Academy of Sciences, Beijing
100190, People’s Republic of China}

\author{Hartmut L\"owen}
\affiliation{Institut f\"ur Theoretische Physik II: Weiche Materie, Heinrich-Heine-Universit\"at D\"usseldorf, 40225 Germany}

\author{Margaret Rosenberg}
\email{rosenberg@thphy.uni-duesseldorf.de}
\affiliation{Institut f\"ur Theoretische Physik II: Weiche Materie, Heinrich-Heine-Universit\"at D\"usseldorf, 40225 Germany}

\date{\today}

\begin{abstract}
Hyperuniformity, the anomalous suppression of long-range fluctuations, occurs in a variety of materials and biophysical processes. It is often observed in conjunction with activity. Here, we investigate this interplay in the three-dimensional one-component plasma, a prototypical class I hyperuniform system, using active Brownian, active Ornstein-Uhlenbeck and active Langevin dynamics. Using simulations, we show that all three active models remain class I hyperuniform, as the structure factor satisfies $S(k) \sim k^2$ as $k\to 0$. For active Langevin systems, there is an additional intermediate scaling regime where $S(k) \sim k^{\alpha}$ with $\alpha > 2$, before crossing over to the $k^2$ scaling regime at small $k$. In terms of dynamical properties, we find a strong expected signature of caging in the mean-squared displacement in the passive limit, which is partially suppressed at higher P\'eclet numbers. Furthermore, we apply different definitions of active temperature to the system, and show that these do not lead to a well-defined active system temperature. This is further supported by our derivation of an analytical expression for $S(k)$ in the limit of $k\to 0$ using a microscopic theory, which provides an approximation for a hyperuniform temperature in terms of activity parameters and interaction strength. In summary, this work presents insight into the combination of activity and hyperuniformity in the limit of strongly charged systems. We find that while activity can substantially modify structure and dynamics, the asymptotic hyperuniformity class of the system is preserved.
\end{abstract}

\maketitle

\section{\label{sec:intro}Introduction}
\noindent

Hyperuniformity is a rapidly developing research topic in physics\cite{torquato_local_2003, gabrielli_2002, Lei2019, jiao_2022, salvalaglio_2020, Leoni2025}, mathematics\cite{Ghosh_2017, torquato_hidden_2019, bjorklund_2024, klatt_2020}, materials science\cite{yu_2021, gorsky_2019, florescu_2009, Klatt_2022}, and biology\cite{jiao_2014, Huang2021}. The term itself refers to its key structural property: the anomalous suppression of longe-range density fluctuations \cite{torquato_local_2003, Torquato2018}. Unlike conventional disordered systems, where the fluctuations of the number of particles inside an observation window scale with its volume, in a hyperuniform system the number variance grows more slowly than the volume of the observation window. Hyperuniformity can occur in both ordered and disordered systems, making it a unifying concept that bridges crystalline materials and amorphous systems. One prototypical example is the one-component plasma \cite{martin_charge_1980, lebowitz_charge_1983, Hansen2013403}, a system consisting of charged particles with an implicit neutralizing background, rendering the system charge-neutral. 

Although the previous example was a classical, equilibrium system, many non-equilibrium and active matter systems exhibit hyperuniformity\cite{Loewen_2026_KIM}, such as cellular structures\cite{Tang2024}, chiral active particles in two dimensions \cite{Kuroda2023, Lei2019}, circular swimming algae \cite{Huang2021}, or active nematics \cite{ delaCotte2025}. More abstractly, hyperuniformity can be found in active continuum models \cite{Lei_Ni-2019, Backofen2024, Zheng2024, DeLuca2024} as well. By active matter, we refer to out of equilibrium systems where energy is converted into motion or mechanical forces\cite{teVrugt2026}, including self-propelled particles, which are plentiful in nature\cite{Bechinger_2016,Cavagna_2014} and synthetic systems\cite{Bechinger_2016,Scholz2018}. However, the interplay between activity and structure formation cannot be summarized in a simple, sweeping statement, as it depends strongly on the system\cite{Lei_2025, Zheng2024, peng2026}.

Can we therefore create a simple, minimal model system which combines equilibrium hyperuniformity and activity? Here, we simulated the active one-component plasma. As discussed previously, the simplest model for a charged system, a one-component plasma (OCP)\cite{Levin_2002}, exhibits an interparticle power law repulsion which gives rise to hyperuniformity \cite{Diamant2024}. One-component models of plasma have been well studied, and are still used in warm dense matter \cite{Clerouin_2016}. In the two dimensional OCP case, it was recently proven even in strict mathematical sense that the system with logarithmic interaction is hyperuniform for all temperatures \cite{Leble_2026}. Beyond hyperuniformity, passive systems such as dusty or complex plasmas\cite{Ivlev_2012, Fortov_2004, Chaudhuri_2011,Messina2011, Jiang2022, Bonitz_2010, Miao2025} and strongly coupled plasmas \cite{Arkhipov_2017, Arp_2004} have been well studied in theory and simulation. In terms of active systems, active Janus particles suspended in a plasma have been studied experimentally, where they were shown to exhibit looped trajectories with a non-Maxwellian velocity distribution\cite{Nosenko2020}. To avoid the modeling of more complex electrostatic interactions\cite{Huang_2023, Boon_2023, Klapp_2016, Sahin_2014}, in particular those that could be experienced by active swimmers\cite{chakraborty2026}, this work presumes the simplest possible case of an OCP with no boundaries, composed of point-particles interacting via a Coulomb potential. The diffusion of charged particles in charged environments is commonly studied with overdamped Brownian dynamics, e.g., in\cite{Avni_2021}. Here, we simulate the active OCP with Langevin and Brownian dynamics. 

The remainder of the manuscript is structured as follows. The simulation implementation is described in Sec. \ref{sec:methods}. Firstly, we revisit the passive OCP, and characterize its most relevant attributes from the perspective of hyperuniformity in Sec. \ref{sec:passive}. From this baseline, we explore and contrast three simple models in Sec. \ref{sec:active}; the active Ornstein-Uhlenbeck particles (AOUP), active Brownian Particle (ABP) and the active Langevin particle. After evaluating definitions of active temperature for the system, we present a linearized stochastic theory of density fluctuations and conclude by discussing the persistence time dependency.

\section{\label{sec:methods}Methods}

The simulation data shown were obtained by performing Brownian and Langevin Dynamics simulations, using ESPResSo version 5.0.0 \cite{Weeber24, weik19a, EspressoV500}. These were carried out in 3D, with periodic boundary conditions to mimic a larger system. The particle number $N$ and simulation volume $V=L^3$ were kept constant, and the particles are coupled to a heat bath with fixed temperature $T$, which corresponds to the $NVT$ ensemble for simulations where the activity is set to zero. The long-range Coulomb interactions were calculated with the P3M method \cite{Deserno_1998} implemented for GPU in ESPResSo. 

\begin{figure}
  \centering
  \includegraphics[width=0.4\textwidth]{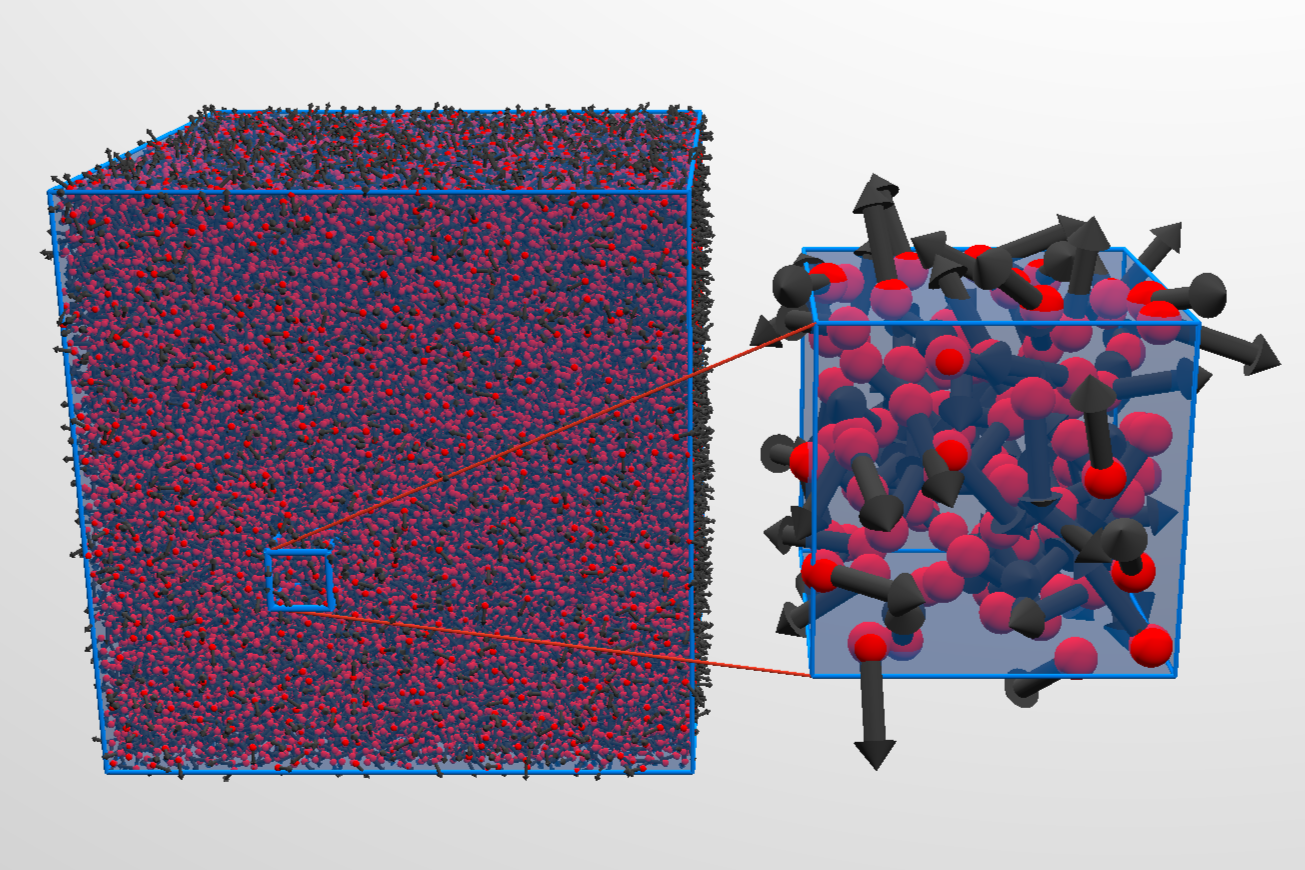}
  \caption{Simulation sketch of an active COP with $N=100,000$ particles. Charged particles (red, orientation indicated by black arrows) are placed in a simulation box (blue lines) with periodic boundaries. The background is implicit, and indicated in blue.}
  \label{fgr:scematics}
\end{figure}

The simulation units are defined by the Wigner–Seitz radius $a = (4\pi \rho_0/3)^{-1/3}$, where $\rho_0 = N/V$ is the number density, the thermal energy scale $\kb T$ and the persistence time $\tau = 1/(2\DR)$, where $\DR = \kb T/ \gR$ is the rotational diffusion and $\gR$ is the rotational friction. There are three key non-dimensional parameters to parameterize the state of our system. First, the Coulomb coupling parameter $\Gamma = Q^2/(a \kb T) = q^2/(4\pi\epsilon_0 a \kb T)$, with the particle's electric charge $q$, and the vacuum permittivity $\epsilon_0$, describes the state of the plasma as in simulation. We fix $\kb T = \beta^{-1} =1$ and use the number density $\rho_0 = 3/(4\pi)$, resulting in a simulation box length $L = (4\pi N/3)^{1/3}a$. This makes our definition of $\Gamma$ consistent with the plasma literature. Second, the P\'eclet number $\Pe= v_0 a/\DT$, where $v_0$ is the steady-state active velocity and $\DT$ is the translational diffusion, quantifies the activity in the system, which is controlled in simulation by varying $v_0$. This leaves the translational diffusion $\DT = \kb T/\gT$ (or equivalently, the translation friction $\gT$) as a free parameter, since the typical Einstein relation between rotational and translational diffusion does not necessarily apply to plasma. Therefore, our third dimensionless parameter $\kappa = \DT/(\DR a^2)$ is the ratio between translational and rotational diffusion. For Sec.~\ref{sec:active} 1--4 we set $\kappa = 1$, i.e., $\gR = \gT a^2$. In Sec.~\ref{ssubsec:persistence_time} $\kappa$ is varied between $0.0002$ and $20$. Additionally, for the Langevin case, particles have a simulation mass $m = m^* \gT/\DR$, where $m$ is the particle mass and $m^*$ a dimensionless parameter to control the mass of the particle. For simplicity, we assumed an overdamped rotational inertia $I = 10^{-3}$. An illustration of the resulting system is shown in Fig.~\ref{fgr:scematics}.

As discussed in the previous paragraph, we consider both Brownian and Langevin Dynamics, as well as two different models of activity: active Ornstein-Uhlenbeck particles (AOUP) and active Brownian particles (ABP). In the Langevin Dynamics simulations, we model activity with the same velocity term as for active Brownian particles. The equations of motion therefore read:
\begin{equation}\label{eq:motion_abp_translation}
    m \ddot{\vec{r}}_i + \gT \dot{\vec{r}}_i = -\vec{\nabla}_i U_C + \gT v_0 \hat{u}_i + \sqrt{2\gT \kb T} \vec{\xi}_i 
\end{equation}
\begin{equation}\label{eq:motion_abp_rotation}
    \gR \dot{\hat{u}}_i = \sqrt{2 \gR \kb T} \vec{\eta}_i \times \hat{u}_i , 
\end{equation}
where $\vec{\xi}_i$ and $\vec{\eta}_i$ are zero-mean Gaussian white noise, $\vec{\nabla}_i$ the gradient with respect to the $i$-th particle, and $m=0$ for the Brownian case. The interaction energy $U_C$ is given by 
\begin{equation}
    U_C = \frac{1}{2} \sum_{\substack{k,l = 1 \\ k\neq l}}^N \sum_{\vec{n}\in\mathbb{Z}^3} \frac{\Gamma a}{\beta} \frac{1}{|\vec{r}_k-\vec{r}_l + \vec{n}L|} + \frac{1}{2} \sum_{k = 1}^N \sum_{\vec{n}\in\mathbb{Z}^3\setminus \{0\}} \frac{\Gamma a}{\beta} \frac{1}{| \vec{n}L|} .
\end{equation}

As the Ornstein-Uhlenbeck model of activity is not yet included in ESPResSo, we implemented it via modifications to the ESPResSo version 5.0.0 Brownian Dynamics implementation. The new equations of motion for AOUP particles are 
\begin{equation}\label{eq:motion_aoup_translation}
    m \ddot{\vec{r}}_i + \gT \dot{\vec{r}}_i = -\vec{\nabla}_i U_C + \gT \vec{v}_i + \sqrt{2\gT \kb T} \vec{\xi}_i ,
\end{equation}
\begin{equation}\label{eq:motion_aoup_rotation}
    \tau \dot{\vec{v}}_i = - \vec{v}_i + \sqrt{2 \Da} \vec{\eta}_i .
\end{equation}
Here is $\tau$ the persistence time and $\Da$ the active diffusion coefficient. To match the ABP simulations, we set in Sec.~\ref{sec:active} 1--4 $\tau^{-1} = (d-1) \DR$ and $\Da = v_0^2\tau / d$, where $d = 3$ is the dimension \cite{Wittmann_2017}. In Sec.~\ref{ssubsec:persistence_time} we vary $\kappa$ and, consequently, the persistence length $\tau$. Moreover, we are only considering the overdamped case of the AOUP, i.e., neglect the term $m \ddot{\vec{r}}_i$. 

The following simulation protocol was used. For all structural results, the number of particles was set to $N = 10^5$ for Brownian and AOUP Dynamics and $N = 4\times10^5$ for Langevin Dynamics. The time-step was set to $\mathrm{dt} = 0.001 a^2/\DT$. In order to span sufficient timescales for the mean-square displacement (MSD), additional simulations were run for a reduced system of $N=5000$ particles for a total of $10^6$ simulation steps.

In each system, the particles' starting positions and orientations (via the particle director) were randomized. For AOUP, the active forces were initialized as zero. After this, a warm-up routine consisting of an initial steepest-descent warm-up (to resolve any possible overlaps) for $1000$ steps and an extended-warm-up period of $15 \times 2000$ integrations, the duration of which was chosen based on the maximum equilibration time for passive systems. After this, each run was sampled $50$ times, with a separation of $10^4$ time-steps for Brownian and AOUP Dynamics and $25$ samples with a separation of $10^3$ time steps for Langevin Dynamics. In Sec.~\ref{ssubsec:persistence_time}, where we explore the effects of varying $\kappa$ and consequently the persistence time, the time step is constant for each individual run. However, for simulations where the persistence time $\tau$ would be smaller than $\mathrm{dt}$, we reduce $\mathrm{dt}$ by a factor of $10$, and extend the total number of runs by a factor of $10$. For $\kappa \geq 0.1$, we run simulations with $N = 4\times10^5$ particles.

To study the structural property of the system, we calculated the empirical structure factor 
\begin{equation}\label{eq:structure_factor}
    S(\vec{k}) = \frac{1}{N}\left\vert\sum_{i = 0}^N \exp(-i \vec{k}\cdot \vec{r}_i)\right\vert^2 .
\end{equation}
Since we have a periodic simulation box with side length $L$, we consider only $\vec{k} = 2\pi\vec{n}/L$ with $\vec{n}\in \mathbb{Z}^3$. As the system is isotropic, the structure factor only depends on the magnitude $|\vec{k}| = k$. To determine the prefactor $A$ of the $S(k) \sim Ak^2$ scaling for $k\to 0$, we average over $S(\vec{k})/k^2$. This is the maximum likelihood estimator for the prefactor under the assumption of hyperuniformity in the hyperuniformity test\cite{Klatt2026}. To assess the error of the estimator, we used bootstrap algorithm and plot the $95\%$ confidence interval. The upper bound on $k$ depends on the underlying physics of the system: for consistency across parameters, this was fixed as the largest $k_{max}$ for which the relative error of the fit was at most $0.05$. 

\section{Results and Discussion}

\subsection{The passive one-component plasma \label{sec:passive}}
\begin{figure}
    \centering
    \includegraphics[width=0.45\textwidth]{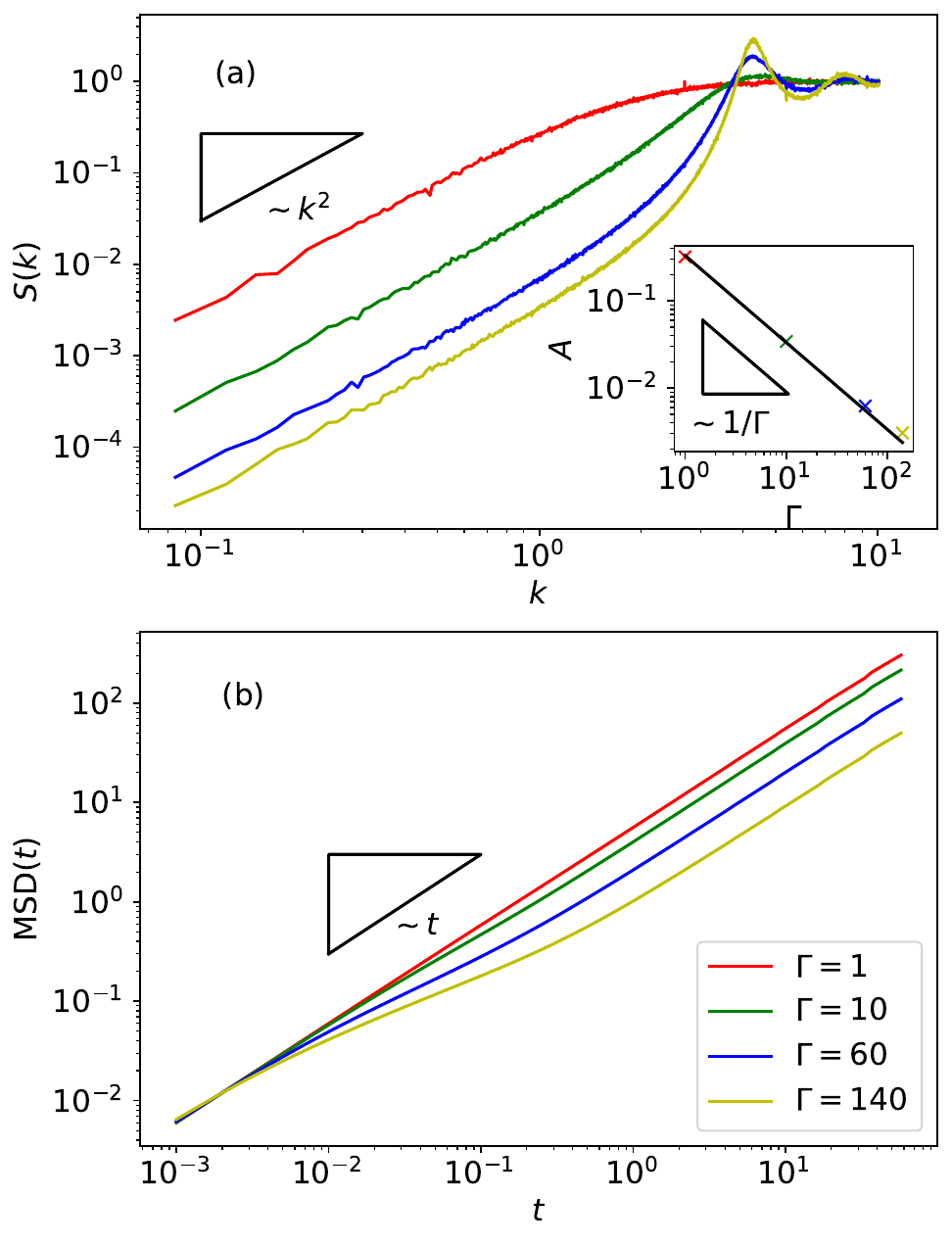}
    \caption{Structural (structure factor, top) and dynamic (mean-squared displacement, bottom) characterization of the passive OCP in the overdamped (Brownian Dynamics) regime. Different values of the OCP coupling parameter $\Gamma$ are indicated by different colors. The inset characterizes the $A$. In the upper plot, we show that the structure factor scales with a slope of $\alpha = 2$ (note reference $k^2$ in black), indicating Class I hyperuniformity. In the inset, we illustrate that the numerical confirmation of the $A = 1/3\Gamma$ scaling. Finally, the mean-squared displacement shows a caging effect for increasing $\Gamma$.}
  \label{fgr:Fig_Brownian_OCP}
\end{figure}

To establish a baseline for the hyperuniformity in the OCP, we compute and analyse the structure factor $S(k)$ for different values of the coupling parameter $\Gamma$ in the absence of activity, as seen in Fig.~\ref{fgr:Fig_Brownian_OCP}(a). To support our assertion that the OCP is hyperuniform, we consider the limit of $k \to 0$, where the structure factor behaves as $S(k) = A k^\alpha + o(k^\alpha)$. We can see clearly that for each of the $\Gamma$ shown, the slope $\alpha = 2$, which corresponds to the expected hyperuniformity of Class I. To forestall concerns about the limits of numerical approximation, we additionally confirmed the hyperuniformity of class I by analysing the data via the hyperformity tests put forward by Klatt et al.\cite{Klatt2026}. Based on the two dimensional case\cite{Leble_2026}, and similar work on systems with repulsive power-law potentials\cite{Diamant2024}, this finding is not unexpected. However, it can be unintuitive from a physics perspective. It can be helpful to recall that $S(k)$ measures the amplitude of a density wave of the charged particle with wavenumber $k$. In a plasma, the neutralizing background is not compressed and suppresses large scale density fluctuations, which in turn enables the hyperuniformity.

Another important structural finding concerns the prefactor $A$. This is shown in Fig.~\ref{fgr:Fig_Brownian_OCP}(a) inset, where we numerically show that $A$ is approximately $1/(3\Gamma)$. This result is an analytical correspondence, known as the Stillinger–Lovett sum rule \cite{Tamashiro_1999, Hansen2013403, Baus_1978}, which shows that the structure factor is $S(k) = (ka)^2/(3\Gamma) + \mathcal{O}(k^4)$ for $k\to 0$ ($a = 1$ in simulation units).

Although these simulations were carried out in equilibrium, we introduce the mean squared displacement (MSD) to characterize the dynamics of the OCP as a reference for the non-equilibrium case. In Fig.~\ref{fgr:Fig_Brownian_OCP}(b), we can see that the MSD of the particles tends towards $6\DT t$ in limit of decreasing interaction strength $\Gamma \to 0$. However, we still see a dependency on $\Gamma$ in the long-time  displacement of the particles, as the strong interactions create a caging effect. This decreases the MSD and the effective long-time diffusion constant $D_{\text{eff}} = \lim_{t\to \infty} \text{MSD}(t)/6t$. The resulting long-time self-diffusion constants are in good agreement with Table 1 of Ref~\cite{Lowen_1993}. 

\subsection{The active one-component plasma \label{sec:active}}

To extend this model to study activity, we explore three of the simplest models of activity: the active Ornstein-Uhlenbeck particle (AOUP) model, the active Brownian particle (ABP) model and the active Langevin particle model. 

\subsubsection{Active Ornstein-Uhlenbeck plasma}

The Active Ornstein-Uhlenbeck particle model provides a minimal theoretical framework to include activity. The equations of motion are \eqref{eq:motion_aoup_translation}, where the activity is represented by an Ornstein-Uhlenbeck process with a Gaussian distribution of $\vec{v}_i$, given by \eqref{eq:motion_aoup_rotation}. The active velocity has varying magnitude and an exponential decaying correlation with characteristic time $\tau$.

As a first question, we check that the hyperuniformity of the OCP is preserved despite the inclusion of activity. This can be seen by the $k^2$ scaling of the structure factor in Fig.~\ref{fgr:Fig_AOUP_ABP}(a). The hyperuniformity with $\alpha = 2$ was again verified using the hyperuniformity test \cite{Klatt2026}. Additionally, we find that activity increases the prefactor $A$ of the $S(k)\approx Ak^2 + o(k^2)$ scaling for $k\to 0$. Regarding the dynamic properties, the activity adds a ballistic regime for small timescales in the MSD, and overcomes the caging effect of the Coulomb interaction even for small $\Pe = 5$. This is also seen in the rapid increase of the Einstein temperature, which will be discussed in Sec. \ref{ssubsec:temp}. Despite the dynamical change due to activity, we find that the hyperuniformity is preserved at every activity strength. 

\subsubsection{Active Brownian plasma}

For our active Brownian particle model, the equations of motion are given by \eqref{eq:motion_abp_translation} with $m = 0$. The activity is implemented through an active force $\gT v_0 \hat{u}_i$ with constant amplitude and a unit vector $\hat{u}_i$ which is subject to a rotational diffusion given by \eqref{eq:motion_abp_rotation}. 

\begin{figure}
    \centering
        \includegraphics[width=0.45\textwidth]{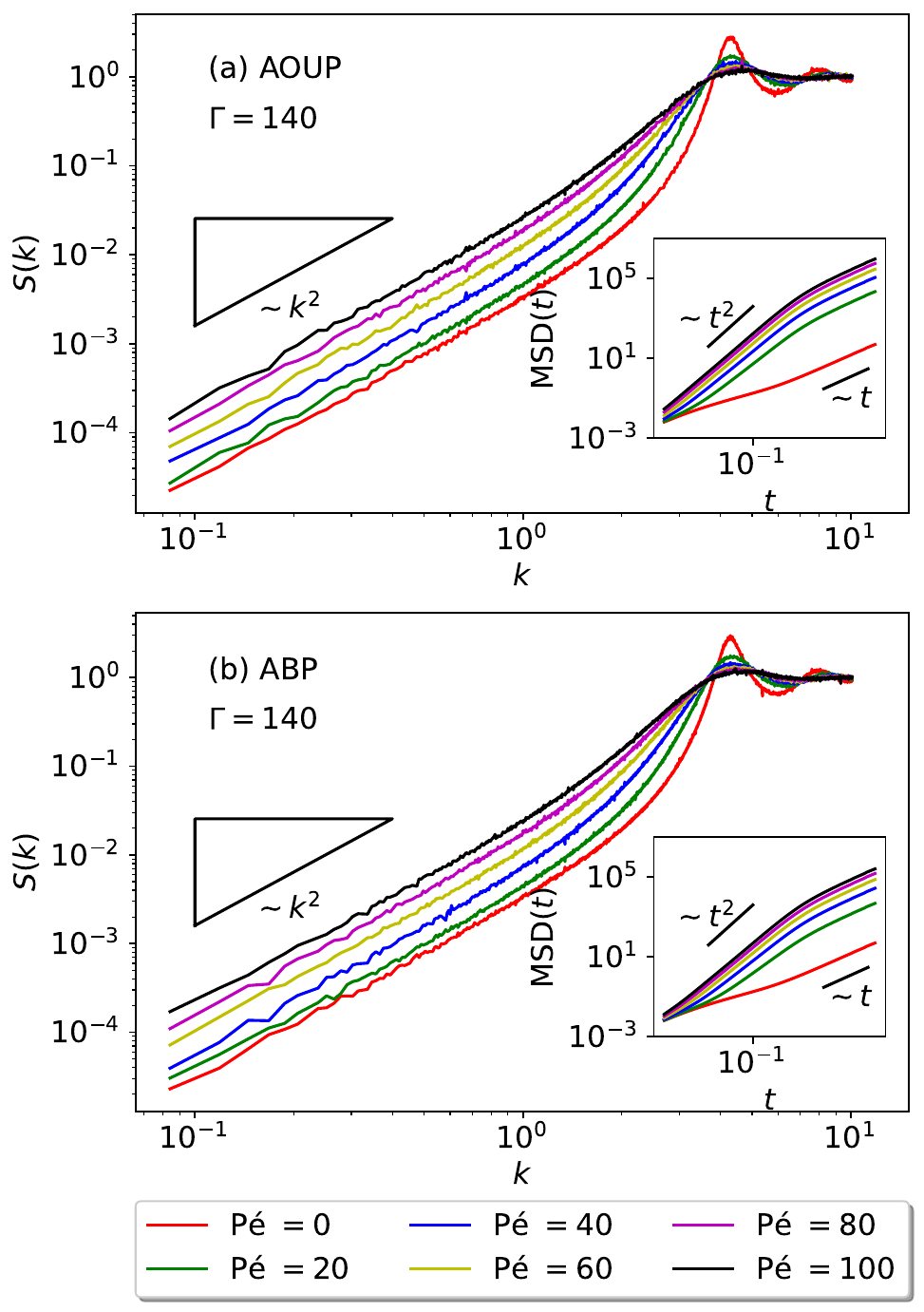}
    \caption{Structure factors for AOUP (a) and ABP (b), with $\Gamma = 140$ and different P\'eclet indicated by different colors. Note the reference bar proportional to $k^2$. We find that the exponent $\alpha = 2$ is invariant under different activity strengths, but the prefactor $A$ increases with increasing P\'eclet. The MSD (inset) now exhibits a ballistic regime due to activity.}
  \label{fgr:Fig_AOUP_ABP}
\end{figure}

As we can observe in Fig.~\ref{fgr:Fig_AOUP_ABP}(b) by the scaling for $k\to 0$, the hyperuniformity persists again despite activity. The hyperuniformity class, i.e., the exponent $\alpha = 2$ is unchanged. This was again confirmed with the test for hyperuniformity \cite{Klatt2026}. We can also observe that the prefactor $A$ grows with increasing activity. As with the AOUP, the activity of the ABPs introduce a ballistic regime in the MSD, where $\text{MSD}(t) \sim t^2$ for small times. 

Effectively, we find that the inclusion of activity still conserves the hyperuniformity, and that both the ABP and AOUP offer numerically equivalent options to study it. One property that does not simply transfer over from the passive case is the scaling of the prefactor $\Gamma$, as the temperature of the system is no longer well-defined. The increase of prefactor $A$ with growing activity can be interpreted as an increasing "hyperuniform temperature" $T_{\text{HU}}$. From a visual inspection, the structure factors of the AOUP and the ABP (Fig.~\ref{fgr:Fig_AOUP_ABP}) look similar to those in Fig.~\ref{fgr:Fig_Brownian_OCP}, leading to an intuition that one might simply define a mapping via the temperature. We will discuss the futility of this intuition in Subsection \ref{ssubsec:temp}.

\subsubsection{Active Langevin one-component plasma}

Although the active Brownian particle model originates from modeling overdamped dynamics, it can also be generalized to consider dynamics where the mass and inertial moment are relevant. For the sake of simplicity, we initially restrict ourselves to considering exclusively a mass $m^* = 0.1$, and do not add an additional term of rotational inertia to the equations of motion \cite{Mandal_2019, Hecht_2022, Das_2019}. 

\begin{figure}
    \centering
    \includegraphics[width=0.5\textwidth]{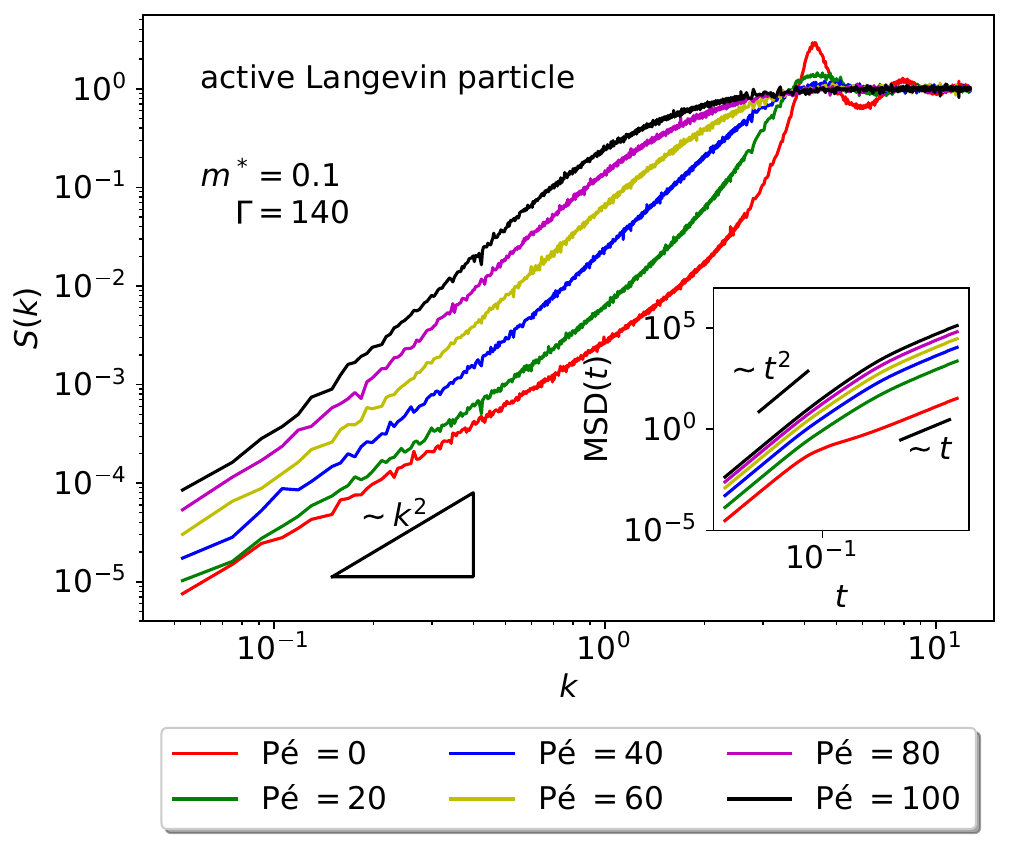}
    \caption{Structure factors for active Langevin, with $\Gamma = 140$, $m^* = 0.1$ and different $\Pe$ indicated by different colors. Note the reference bar proportional to $k^2$. We find an additional intermediate regime with $\alpha>2$ for intermediate $k$, with the $k^2$ scaling for $k\to 0$ is unchanged. In the MSD (inset), we observe the expected a ballistic regime, with an activity-dependent crossover time.}
  \label{fgr:Fig_Langevin}
\end{figure}

As shown in Fig.~\ref{fgr:Fig_Langevin}, the inclusion of inertia and non-zero activity introduces a clear difference compared to the equilibrium or overdamped cases, namely the formation of an intermediate scaling regime of the structure factor $S(k)$ as $k\to 0$. For sufficient activity, the active Langevin OCP structure factor scales as $k^\alpha$ for $\alpha> 2$. However, a calculation of the scaling exponent reveals that the system retains hyperuniformity of class 1 in the $k \rightarrow 0$ limit. The hyperuniformity test also confirmed hyperuniformity for all values of $\Pe$ with $\alpha = 2$. This suggests that inertial activity can be used to fundamentally alter the OCP structure, although the expected dominance of the Coulomb interaction at long range persists. Similar scaling regimes have been found in other work, but as they appear to arise from fundamentally different mechanisms, it is not possible to state a general crossover threshold.\cite{Lei_Ni-2019} In terms of dynamical properties, we observe the expected ballistic regime of MSD $(t)\sim t^2$ for small $t$, with an activity-dependent crossover to linear scaling dependent on the activity. 

\subsubsection{Temperature \label{ssubsec:temp}}

\begin{figure}
    \centering
    \includegraphics[width=0.5\textwidth]{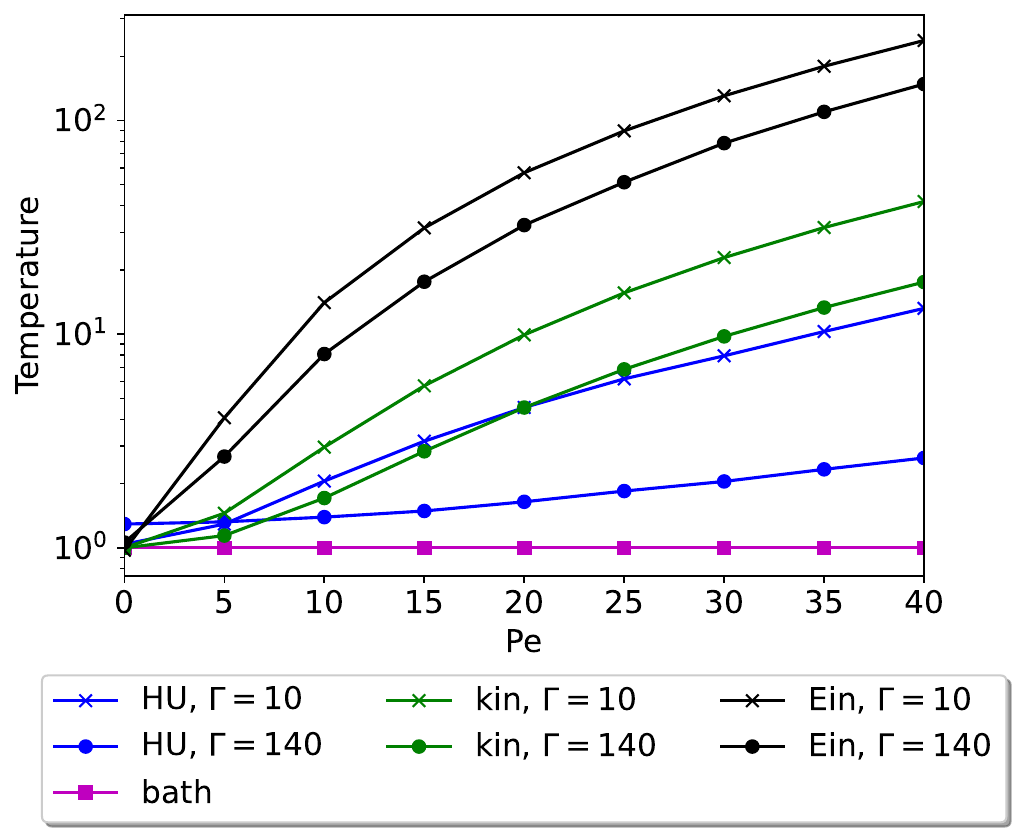}
    \caption{Different temperatures indicated by different colors with respect to $\Pe$. The hyperuniform (HU in blue) temperature is calculated with the prefactors $A$ of ABPs and the relation $A = 1/(3\Gamma_{\text{eff}}) = T_{\text{HU}}/(T3\Gamma)$. The kinetic temperature (kin in green) is the mean kinetic energy per particles and spatial dimension of an ABP with $m^* = 0.1$. The Einstein temperature (Ein in black) is defined as $\kb T_{\text{Ein}} = \gamma_{\text{eff}} D_{\text{eff}}$, with the effective long-time diffusion constant $D_{\text{eff}}$ and the effective friction coefficient $\gamma_{\text{eff}}$. The bath temperature is the temperature of the surrounding medium, and determining the thermal fluctuation. It is plotted in a semilog plot.} 
  \label{fgr:Temp_semilog}
\end{figure}

There is no universally agreed-on definition of temperature for active systems\cite{Hecht_2024,teVrugt2026}. The temperature of the OCP is a key component of $\Gamma = q^2/(a \kb T)$, which suffices to describe the equilibrium structure. As the inertial-free active OCPs appear structurally similar to the passive case, we sought to find a suitable non-equilibrium temperature to describe the systems. We computed the following three temperature candidates for active systems: the kinetic temperature, the Einstein temperature, and a "hyperuniform temperature". The first two follow the conventions laid out in \cite{Hecht_2024}, while the third is a definition we propose based on a generalization of the relation between the passive prefactor $A$ and the (passive) bath temperature. The results are shown in Fig.~\ref{fgr:Temp_semilog}, with the temperature of the surrounding bath (pink) as a reference. 

From the intuitive perspective that including activity makes particles faster, and therefore warmer, one more suitable candidate would be the kinetic temperature $\kb T_{\text{kin}}:= m/(3N) \sum_{i=1}^N \langle v_i^2\rangle$, shown in green circles ($\Gamma = 140$) and crosses ($\Gamma = 10$). Since this definition of temperature requires a non-zero mass, we consider the kinetic temperature only for the inertial active Brownian OCP. 

Alternatively, the Einstein temperature is a common candidate for active temperatures, relying on the effective long-time diffusion constant. This is defined as $\kb T_{\text{Ein}} = \gamma_{\text{eff}} D_{\text{eff}}$, where $D_{\text{eff}}$ is the long time diffusion constant. As the limit case of non-interacting particles is perhaps not the most appropriate for an unscreened Coulomb OCP, we consider the effective friction coefficient $\gamma_{\text{eff}} = \lim_{t\to \infty} F/\langle v_x(t)\rangle$, where $v_x(t)$ is the velocity in $x$ direction of a tracer particle which is subject to a constant force $\vec{F} = F\vec{e}_x$ in $x$-direction. The results are shown in black circles for $\Gamma = 140$ and crosses for $\Gamma = 10$.

Clearly, none of these temperatures agree. Therefore, we define a system specific temperature, inspired by the role of $\Gamma$ and its scaling with the structure prefactor $A$ in the passive case. As an initial approximation, we assume the relation $A = 1/(3\Gamma)$ holds. Thus we map the prefactor $A$ to an effective $\Gamma$, and define the hyperuniform temperature $\kb T_{\text{HU}} = \kb T A 3\Gamma$. As we will discuss in the following section, this is essentially a zero-th order approximation to $S(k)$, in the $k\to 0$ limit. The resulting temperatures are shown in blue for varying $\Gamma$ (crosses and circles). As the relation $A = 1/(3\Gamma)$ deteriorates at higher $\Gamma$ as in inset of Fig.~\ref{fgr:Fig_Brownian_OCP}(a), these candidates slightly deviate from the equilibrium temperature ($\kb T = 1$) in the low-activity and strong interaction limit.

We can see in Fig.~\ref{fgr:Temp_semilog} that all temperatures differ significantly. Clearly the bath temperature, which is included as a reference, does not capture the relevant physics induced by the activity. The Einstein temperature strongly relies on diffusion, which in our case is significantly affected by the caging of the OCP, especially at higher densities. While the kinetic temperature is the most plausible of the naive candidates, it is not linked to the specific physical context of the system. The hyperuniform temperature $T_HU$ serves its purpose here, as it characterizes the hyperuniform regime of interest and is, for this study, the desired definition of temperature. Therefore, we seek analytical insight into this new quantity.

\subsubsection{Analytical Derivation of the Structure Factor}

In this section, we describe our theoretical result for the structure factor $S(k)$, the detailed derivation of which can be found in the Appendix. First, we express the structure factor $S(k)=\left\langle n^2 \right\rangle$ via the normalized density-mode amplitude $n$. Similar to other work on active strongly-interacting fluids\cite{Tociu_2022}, we use mean-field theory to describe the Coulomb interactions, and derive the reduced stochastic equation for $n$. Since we are interested in the steady state, we can solve for the stationary moments and thus obtain:
\begin{equation}
 S(k)\simeq A(ka)^2,\qquad
 A=\frac1{3\Gamma} \left[1+\frac{\kappa\Pe^2}{6+9\Gamma\kappa}\right],
 \label{eq:finalA}
\end{equation}
where $\kappa = \DT/(\DR a^2)$ is the ratio between translational and rotational diffusion. Activity adds the positive contribution $(ak)^2 \kappa\Pe^2/([6+9\Gamma\kappa]3\Gamma)$ to the passive term $(ak)^2/(3\Gamma)$, while both are proportional to $k^2$. The competing time scales are given by the Coulomb interaction $1/\lambda_C = a^2/(3\DT\Gamma)$ and the persistence time of the activity $\tau$. If $\lambda_C\tau =3\Gamma\kappa/2 \ll 1$, the propulsion changes direction rapidly relative to the density relaxation and acts approximately as extra white noise.If $\lambda_C\tau =3\Gamma\kappa/2 \gg1$, the restoring force acts while the active motion is still persistent. A slow push can be balanced by a restoring displacement. The persistence protocol matters. At fixed $\Pe$,
\begin{align}
    \frac{1}{3\Gamma} \frac{\kappa\Pe^2}{6+9\Gamma\kappa} \longrightarrow \frac{\Pe^2}{27\Gamma^2} \qquad(\kappa\to\infty),
\end{align}
so the contribution increases and saturates in this expression.

\begin{figure}
    \centering
    \includegraphics[width=0.45\textwidth]{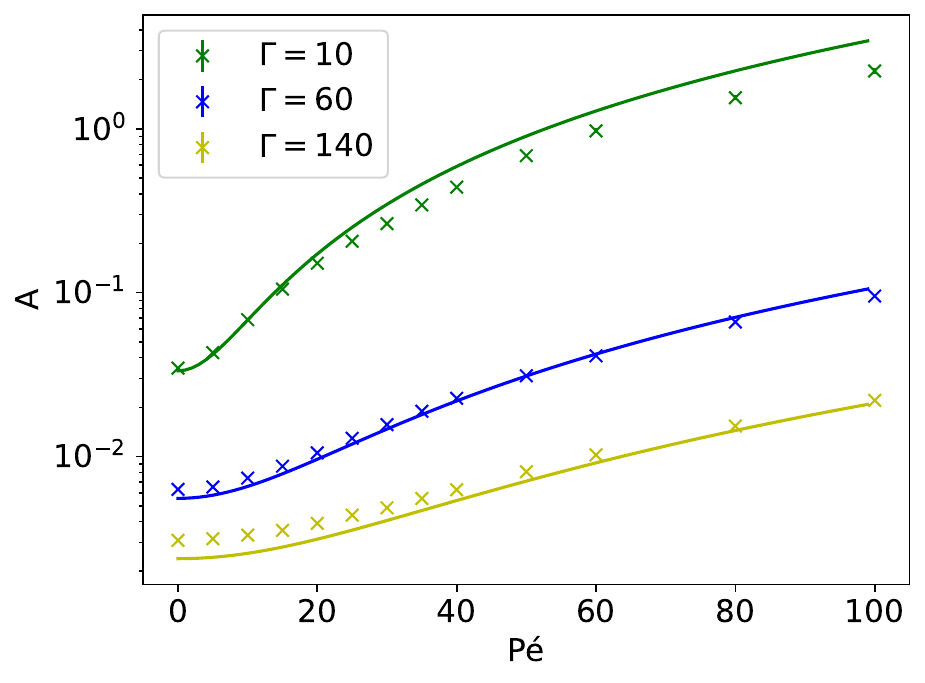}
    \caption{The hyperuniform prefactor $A$ as predicted by theory (lines, Eq ~\eqref{eq:finalA}) and calculated from simulation data (crosses). We see strong agreement at most intermediate values of $\Gamma$ and $\Pe$.}
  \label{fgr:Fig_Theory}
\end{figure}

In Fig.~\ref{fgr:Fig_Theory}, we compare our simulation results for an ABP OCP with the linearized stochastic theory of density fluctuations. Even though the theory is only first-order, we see very good agreement overall, especially at intermediate values of $\Gamma$ and $\Pe$. There are two systematic areas of deviation. For intermediate to high $\Gamma$ and low $\Pe$, this is the same issue found in the passive OCP (inset of Figure \ref{fgr:Fig_Brownian_OCP} (a)), where agreement worsens in the high $\Gamma$ limit. For low $\Gamma$ and high $\Pe$, where the effects of the Coloumb contribution are the weakest, we see the same qualitative trend but quantitative disagreement. However, it must be noted that this is the "noisiest" region of the $\Gamma$, $\Pe$ phase diagram, where the influence of the Coulomb interaction is the weakest: this means that both the simulation error bars are larger, and the contribution of the first-order terms neglected in our derivation may be more significant. 

\subsubsection{Persistence time dependency \label{ssubsec:persistence_time}}

The inconsistency of Einstein temperature with our hyperuniform temperature suggests that variation of both $v_0$ and $\tau = \Da d/v_0^2$ of an AOUP OCP can give rise to distinct active behavior in the hyperuniform regime. This can also be seen from the form of Eq.~\eqref{eq:finalA}, as varying $\tau=1/(2\DR)$ at constant $\DT$ is equivalent to varying $\kappa$. To this end, we choose a parameter set with lower structuring ($\Gamma = 10$) and sufficient activity ($\Pe = 60$) and varied the persistence time $\tau$ by varying the dimensionless parameter $\kappa$. While doing so, we kept $v_0$ constant, so $\Da/\tau = v_0^2/d$ remains constant as well. 

\begin{figure}
    \centering
    \includegraphics[width=0.474\textwidth]{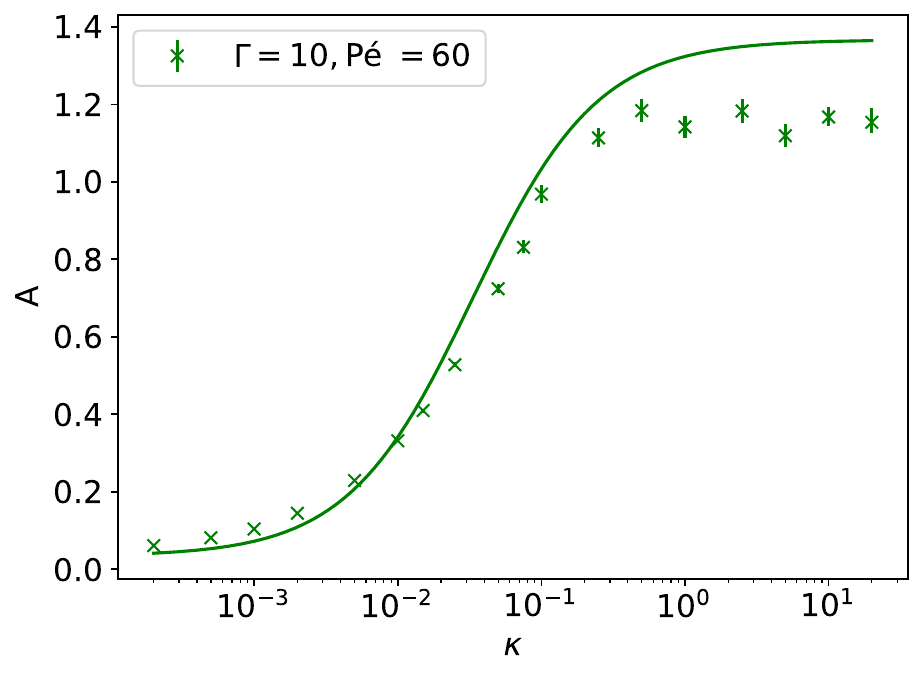}
    \caption{The hyperuniform prefactor $A$ at varying $\kappa$, the ratio between translational and rotational diffusion, for AOUP particles at $\Gamma=10$ and $\Pe =60$. For small $\kappa$, the prefactor $A$ approaches the equilibrium value at $1/30$. With rising persistence time, $A$ increases and reaches a plateau level. } 
  \label{fgr:aoup_kappa}
\end{figure}

In Fig.~\ref{fgr:aoup_kappa} we plot the prefactor as a function of $\kappa$ and contrast it with theory. In the limit $\kappa \to 0$ (and therefore $\tau\to 0$), the active velocity $\vec{v}_i$ becomes uncorrelated; thus, this is the limit to the passive Brownian particle. We can observe that for small $\kappa$, the prefactor approaches the equilibrium value. As we increase the persistence time, the prefactor increases and plateaus. This means that, above a certain persistence time, further increasing the persistence does no longer change the hyperuniform structure of the active OCP at all. The formation of a plateau for $\tau \to \infty$ can be understood from the derivation of the theory; if $3\Gamma\kappa/2 \gg 1$, the repulsive force of the interaction acts on a shorter time scale than the persistence time. Further increasing $\tau$ cannot change the structure. Despite being a parameter set chosen at low agreement of simulation with first-order theory, we find that the predictions agree qualitatively: the increase in $A$ begins at lower $\tau$, and saturates more rapidly, but the overall form is clear.

\section{Conclusion}

In combining a hyperuniform OCP with several different implementations of activity, we have found a robust model system of hyperuniformity class I with an exponent of $\alpha = 2$. We find that hyperuniformity persist regardless of the strength of activity. Despite the apparent simplicity of the model, we can find environmental effects such as caging, different scaling regimes via the introduction of inertia and structuring that defies a simple adjusted temperature mapping. We have characterized both the structure and dynamics, as well as a novel definition of a hyperuniform temperature to describe the effects of activity in the system. In addition to the simulations, we present a linearized stochastic theory of density fluctuations for $S(k)$ in the limit of $k\to 0$ which shows very good agreement with the simulation data, and discuss the role of the persistence time $\tau$. 

This approach shows how the dynamic properties and much of the structure of a strongly charged system can be altered without affecting the asymptotic hyperuniformity class, so long as the long-range interactions are conserved. Here, the bare activity does not induce hyperuniformity, nor can it destroy hyperuniformity. This underlines that hyperuniformity is a strong property of interacting systems. This system can serve as a basis for better understanding hyperuniformity in active systems, as well as characterizing length scales at which dynamics can be used to tune the structure under conservation of the hyperuniformity.

\appendix*
\section{Derivation of the structure factor}\label{sec:appendix}
The equations of motion are given by ~\eqref{eq:motion_abp_translation} for ABP and ~\eqref{eq:motion_aoup_translation} for AOUP with $m = 0$. For notational convenience, we will use $\vec{v}_i$ to refer to the active velocity in both cases. For ABPs, the active velocity is $\vec{v}_i = v_0\vec{u}_i$ with constant $v_0$ and $|\vec{u}_i|=1$. For AOUPs, the active velocity is an Ornstein-Uhlenbeck process with $\tau \dot{\vec{v}}_i = - \vec{v}_i + \sqrt{2 \Da} \vec{\eta}_i$. We also write the interaction energy of a pair of particles as $u_C(r)=Q^2/r$.

In a mean-field description, the density fluctuation $\delta\rho$ creates a potential energy per particle
\begin{equation*}
    \psi(\vec{r},t)=\int \dd^3r'\, u_C(\vec{r}-\vec{r}')\delta\rho(\vec{r}',t). 
\end{equation*}
For a nonzero wave vector $\vec{k}=2\pi\vec{n}/L$ with $\vec{n}\in\mathbb{Z}^3/\{0\}$, define
\begin{equation*}
    \widehat\rho_{\vec{k}}(t)=\sum_j e^{-\iu\vec{k}\cdot\vec{r}_j(t)},\qquad 
    S(k,t)=\frac1N\av{|\widehat\rho_{\vec{k}}(t)|^2}.
\end{equation*}
In an isotropic state the result only depends on $k=|\vec{k}|$. We also note that our requirement that $\vec{k}$ is nonzero allows us to replace $\widehat\rho_{\vec{k}}(t)$ with the Fourier transform of the density fluctuation $\delta \widehat\rho_{\vec{k}}(t) = \widehat\rho_{\vec{k}}(t) - N \delta_{\vec{k}, 0}$. 

The structure factor can be rewritten as the real (or imaginary) part of the normalized Fourier density, since the real (denoted by $\Re$) and imaginary parts have the same mean and variance 
\begin{equation}
    n(t)=\sqrt{\frac2N}\Re \left[\sum_je^{-\iu \vec{k}\cdot\vec{r}_j} \right] =\sqrt{\frac2N}\Re \left[ \widehat\rho_{\vec{k}}(t) \right].
 \label{eq:quadratures}
\end{equation}
This means that we can write $S(k,t)= \av{n^2}$. As we are interested in the stationary state with time-independent statistics, it must hold that $\frac{\dd}{\dd t}\av{n^2}=0$. Taking the time derivative of $n$, Eq.~\eqref{eq:quadratures} leads to 
\begin{equation}
    \dot n = \sqrt{\frac2N}\Re \left[\sum_j - \iu \vec{k}\cdot \dot{\vec{r}}_j e^{-\iu \vec{k}\cdot\vec{r}_j} \right] . 
    \label{eq:n_dot}
\end{equation}

\subsection{Contributions of interaction, activity and thermal noise}
In the following, we denote terms arising from Coulomb interaction with $\big|_{C}$, terms arising from activity with $\big|_{a}$ and terms arising from translational thermal noise with $\big|_{T}$.

\subsubsection{Coulomb interaction}
To calculate the contribution of the interaction, we insert $\dot{\vec{r}}_j = -\gT^{-1}\nabla\psi$ in Eq.~\eqref{eq:n_dot} and use the representation of $\psi$ as the inverse Fourier transform 
\begin{equation*}
    \psi(r,t) = \frac 1V \sum_{\vec{k}'} \widehat u_C(\vec{k}') \delta \widehat\rho_{\vec{k}'}(t) e^{\iu \vec{k}'\cdot\vec{r}} ,
\end{equation*}
with $\widehat u_C(\vec{k})=\int_V \dd^3r\,e^{-\iu\vec{k}\cdot\vec{r}}u_C(\vec{r})$. Since $u_C(\vec{r})\in\mathbb R$ and only depends on $r = |\vec{r}|$, $\widehat u_C(\vec{k}) = \widehat u_C(k) \in\mathbb{R}$, the contribution of the interaction to $\dot n$ is
\begin{align*}
    \left.\dot n\right|_{C} = & -\gT^{-1} \frac 1V \sqrt{\frac2N} \sum_{\vec{k}'} (\vec{k}\cdot \vec{k}')  \widehat u_C(k') \Re \Bigg[\delta \widehat\rho_{\vec{k}'} \underbrace{\sum_j e^{-\iu (\vec{k}- \vec{k}') \cdot\vec{r}_j} }_{= \widehat\rho_{\vec{k} - \vec{k}'}}  \Bigg] . 
\end{align*}
If we split $\widehat\rho_{\vec{k} - \vec{k}'}  = \delta \widehat\rho_{\vec{k} - \vec{k}'}  + N \delta_{\vec{k} - \vec{k}',0}$ and linearize, thus neglecting the term of order $(\delta \widehat\rho_{\vec{k}'} )^2$, 
\begin{align*}
    \left.\dot n\right|_{C} = & - \gT^{-1} \frac NV k^2 \widehat u_C(k) \sqrt{\frac2N}\Re \left[ \delta \widehat\rho_{\vec{k}} \right] = - \gT^{-1} \rho_0 k^2 \widehat u_C(k) n
\end{align*}
In the thermodynamic limit $V\to \infty$ with constant number density $\rho_0 = N/V$, Poisson's equation gives $\widehat u_C(k)=4\pi q^2 /k^2$. Thus $\left.\dot n\right|_{\mathrm C} = - \gT^{-1} \rho_0 4\pi Q^2 n = -\lambda_C n$. With our definitions, $\lambda_C = 3\Gamma\DT/a^2$. 

\label{sec:drives}
\subsubsection{Activity}
The contribution from the activity is obtained by substituting the self-propulsion velocity $\vec{v}_j$ as $\dot{\vec{r}}_j$ into Eq.~\eqref{eq:n_dot}, and we get 
\begin{align*}
    \left.\dot n\right|_{a} 
    = & \underbrace{-\sqrt{\frac{2}{N}}\Re \left[\sum_j \iu (\hat{k}\cdot \vec{v}_j) e^{-\iu \vec{k}\cdot\vec{r}_j} \right]}_{=:w} k
    = kw,
\end{align*}
using $\widehat{k}=\vec{k}/k$ and defining the active current $w$.

\subsubsection{Thermal noise}
\label{sec:thermalnoise}
Since the thermal velocity is a Gaussian white noise that can be modeled with a Wiener process, we have to include a correction from It\^o's formula: 
\begin{align*}
    \left.\dot n\right|_{T} = & - \sqrt{\frac{4\DT}{N}}\sum_j \vec{k}\cdot \vec{\xi}_j \Re \left[\iu e^{-\iu \vec{k}\cdot\vec{r}_j} \right] -
    \underbrace{ \DT k^2 \sqrt{\frac2N} \Re \left[ \sum_j e^{-\iu \vec{k} \cdot\vec{r}_j}  \right] }_{\text{It\^o correction}} \\
    = & - \sqrt{\frac{4\DT}{N}}\sum_j \left[ \sin(\vec{k}\cdot\vec{r}_i) \vec{k}\cdot \vec{\xi}_j\right] - \DT k^2 n . 
\end{align*}
The first term is a sum of independent Gaussian white noise, thus itself a Gaussian white noise with variance $4\DT k^2 \sum_j \sin^2(\vec{k}\cdot\vec{r}_i) \delta(t)/N$. In a homogeneous ensemble, each particle is equally likely to be found anywhere in the box. Consequently, for a nonzero periodic mode $\av{\sin^2(\vec{k}\cdot\vec{r}_i)}=1/2$ and 
\begin{align*}
    \left.\dot n\right|_{T} \simeq & \sqrt{2\DT} k \xi - \DT k^2 n , 
\end{align*}
with Gaussian white noise $\xi$, i.e., $\av{\xi(t)\xi(t')}=\delta(t-t')$. 

\subsection{The linearized stochastic equation at long wavelengths}
If we combine all contributions, the time derivative of $n$ is
\begin{equation*}
    \dot n=-\Omega(k) n+kw+ \sqrt{2\DT} k \xi ,
\end{equation*}
with density-restoring rate is $\Omega(k)=\lambda_C+\DT k^2$. In the limit $k\to 0$, the density-restoring rate $\Omega(k) \to \lambda_C$, giving
\begin{equation}
    \dot n=-\lambda_C n+kw+\sqrt{2\DT}\,k\xi(t).
 \label{eq:reduced}
\end{equation}
The three terms have simple meanings: Coulomb repulsion drives the density amplitude $n$ back towards zero. The term $kw$ describes changes caused by self-propulsion. The last term describes thermal fluctuations. In this description, we treat the thermal noise and the active forcing as independent. However, the density responds to the active forcing, so $n$ and $w$ can be correlated. We must therefore keep $\av{nw}$ when calculating the variance of $n$. Although we neglect $\DT k^2$ in the restoring rate, we retain the thermal noise because it contributes to the leading $k^2$ term in $S(k)$. This simplified equation also neglects how density changes affect the active current $w$. 

\subsection{Calculating the stationary variance}\label{sec:calculation}
For a homogeneous, nonzero density mode, $\av{n}=0$. Its variance is  $\av{n^2}$, which gives the structure factor $S(k)$. We first calculate how this variance changes with time, and then find its stationary value.

Over a short interval $\Delta t$, Eq.~\eqref{eq:reduced} gives, to leading order,
\begin{align}\label{eq:delta_n}
    \Delta n\simeq(-\lambda_C n+kw)\Delta t +\sqrt{2\DT}\,k\,\Delta B_n.
\end{align}
Here $n=n(t)$ and $w=w(t)$ are evaluated at the beginning of the interval. The new Brownian increment satisfies $\av{\Delta B_n}=0$ and $\av{(\Delta B_n)^2}=\Delta t$. It is independent of the present values of $n$ and $w$. Consequently, $\av{n\Delta B_n} = \av{w\Delta B_n} =0$. By definition, the updated amplitude is $n(t+\Delta t)=n+\Delta n$. Combining this with Eq.~\eqref{eq:delta_n}, we can calculate the time derivative of $\av{n^2}$ as
\begin{align*}
    \frac{\dd}{\dd t}\av{n^2} = & \lim_{\Delta t \to 0} \frac{\av{(n+\Delta n)^2} - \av{n^2}}{\Delta t} \\
    = & -2\lambda_C\av{n^2} +2k\av{nw} +2\DT k^2.
\end{align*}
The three terms describe Coulomb relaxation, the contribution from activity, and thermal injection of fluctuations. Thermal noise contributes because its mean square is nonzero, even though its mean is zero.

In a stationary state, $\av{n^2}$ is constant, although $n(t)$ continues to fluctuate. Setting the time derivative of $\av{n^2}$ to zero gives
\begin{align}\label{eq:Sbalance}
    S(k)=\av{n^2}= \frac{k\av{nw}+\DT k^2}{\lambda_C}.
\end{align}
Thus, calculating $S(k)$ requires the density--current correlation $\av{nw}$, which we evaluate in the next subsection.

\subsubsection{Calculating the density--current correlation}
Because Eq.~\eqref{eq:reduced} for $n$ is linear, we can separate its response into an active part $n_{a}$ and a thermal part $n_{T}$ after the initial transient fluctuation has decayed:
\begin{align*}
    n=n_{a}+n_{T}.
\end{align*}
The thermal part is uncorrelated with $w$, so we can write $\av{nw}=\av{n_{a}w}$ and the active part satisfies $\dot n_{a}+\lambda_C n_{a}=kw$. The solution for $n_a$ is
\begin{align*}
    n_{a}(t) = e^{-\lambda_C(t-t_0)}n_{a}(t_0) + k\int_{t_0}^{t} e^{-\lambda_C(t-u)}w(u)\dd u.
\end{align*}
Since $\lambda_C>0$, the initial contribution decays. In the stationary state, we can extend the history into the distant past. Writing $s=t-u$ and taking $t_0 \to -\infty$ then gives
\begin{align}\label{eq:activeconvolution}
    n_{a}(t) = k\int_0^\infty e^{-\lambda_C s}w(t-s)\dd s.
\end{align}
Here $s$ is the time elapsed since an earlier active push, the upper limit $\infty$ therefore includes the entire history. The factor $e^{-\lambda_C s}$ describes how much of the density disturbance created by that push remains at time $t$.

To calculate the density--current correlation, we multiply Eq.~\eqref{eq:activeconvolution} by $w(t)$, then average, which gives
\begin{align*}
    \av{n_{a}w}=k\int_0^\infty e^{-\lambda_C s} \av{w(t-s)w(t)}\dd s.
\end{align*}
Thus, we need to specify how the earlier active current $w(t-s)$ is correlated with its present value $w(t)$. Using the definition of $w$, the correlation reads
\begin{align*}
    \av{w(t-s)w(t)} = & \\ 
    \frac{2}{N} \sum_{j,l} \Big\langle (\hat{k}\cdot \vec{v}_j(t-s)) & (\hat{k}\cdot \vec{v}_l(t)) \sin(\vec{k}\cdot\vec{r}_j(t-s)) \sin(\vec{k}\cdot\vec{r}_l(t)) \Big\rangle .
\end{align*}
If we assume that the active velocity is independent of the position, and use the homogeneity, 
\begin{align*}
    \av{w(t-s)w(t)} = & \av{(\hat{k}\cdot \vec{v}_j(t-s)) (\hat{k}\cdot \vec{v}_j(t)) } \\
    = & \frac{1}{3} \av{\vec{v}_j(t-s) \cdot \vec{v}_j(t) } ,
\end{align*}
where the last equation holds due to isotropy of the system. For the AOUP and ABP models of activity, the velocity autocorrelation is exponentially decays with time scale $\tau$. Therefore, 
\begin{align*}
    \av{w(t-s)w(t)}=\frac{v_0^2}{3} e^{-s/\tau}, \qquad s\geq0.
\end{align*}
Combining all of these considerations, we obtain 
\begin{align*}
    \av{n_{a}w} &=k\frac{v_0^2}{3}\int_0^\infty e^{-\lambda_C s}e^{-s/\tau}\dd s =\frac{v_0^2}{3} \frac{k}{\lambda_C+\tau^{-1}}.
\end{align*}
The factor $e^{-\lambda_C s}$ describes the relaxation of an earlier density disturbance. The factor $e^{-s/\tau}$ describes how the active forcing loses its memory. Their product explains why the two rates, $\lambda_C$ and $\tau^{-1}$, add in the denominator.

\subsection{Structure factor of an active one-component plasma}
Substituting $\av{n_{a}w}$ into Eq.~\eqref{eq:Sbalance} gives the result 
\begin{align*}
    S(k) &\simeq \frac{k^2}{\lambda_C} \left[\DT+\frac{v_0^2/3}{\lambda_C+\tau^{-1}}\right] = (ak)^2 \frac{1}{3\Gamma} \left[1 + \frac{\kappa\Pe^2}{6+9\Gamma\kappa}\right].
\end{align*}

\begin{acknowledgments}
The authors wish to thank Luca Lotz and Jürgen Horbach for valuable discussions. 
This work was supported by the Initiative and Networking Fund of the Helmholtz Association under the call Helmholtz Young Investigator Groups (VH-NG-19-34, DataMat) and by the Deutsche Forschungsgemeinschaft (DFG, German Research Foundation), through the SPP 2265, under Grant Nos.~KL 3391/2-2, WI 5527/1-2, and LO 418/25-2. M.R. acknowledges support from the Alexander von Humboldt-Foundation. 
E.C.O. acknowledges support from the National Natural Science Foundation of China under Grant No. 12361141816.
\end{acknowledgments}

\section*{Author declarations}
\subsection*{Conflict of Interest}
The authors have no conflicts to disclose.

\subsection*{Author Contributions}
\textbf{Christian Bair}: Data curation; Formal analysis; Investigation (equal); Writing – original draft (equal); Software (lead); Visualization; Methodology (equal)
\textbf{Ren\'e Wittmann}: Funding acquisition (equal); Writing – review \& editing (equal); Methodology (equal); Supervision (supporting). 
\textbf{Michael A. Klatt}: Funding acquisition (equal); Writing – review \& editing (equal); Methodology (equal); Supervision (supporting). 
\textbf{Erdal C. O\u{g}uz}: Funding acquisition (equal); Investigation (equal); Writing – original draft (equal); Writing – review \& editing (equal); Conceptualization (equal); Methodology (equal). 
\textbf{Hartmut L\"owen}: Funding acquisition (equal); Writing – review \& editing (equal); Conceptualization (equal); Supervision (equal); Methodology (equal).
\textbf{Margaret Rosenberg}: Investigation (equal); Writing – original draft (equal); Software (supporting); Supervision (equal); Methodology (equal).

\subsection*{Data Availability}
The data that support the findings of this study are available from the corresponding author upon reasonable request.

\section*{References}
\bibliography{hyper-plasma}

\end{document}